\documentclass{aa}  

\usepackage{graphicx}
\usepackage{txfonts}
\usepackage{lipsum}
\usepackage{subcaption}         % necessary for continued figures, example in section 3
\usepackage{lscape}             % to rotate a single page table, example in appendix.
\usepackage{placeins}           % useful with \FloatBarrier, to keep 
\usepackage[colorlinks=true,citecolor=blue]{hyperref}
\usepackage{siunitx}
\usepackage{xcolor}
\usepackage{orcidlink}
\usepackage{natbib}

\usepackage{tablefootnote}
\usepackage[T1]{fontenc}
\usepackage{epigraph}
\usepackage{threeparttable}
\usepackage{soul}
\usepackage{hyperref}

\usepackage{amsmath}
\makeatletter
\@fleqnfalse
\makeatother

\bibpunct{(}{)}{;}{a}{}{,} % to follow the A&A style

\newcommand{\hide}[1]{}
\newcommand{\angstrom}{\textup{\AA}}

\def\NII{[\mbox{N\,{\sc ii}}]}

\def\OIII{[\mbox{O\,{\sc iii}}]}

\def\OII{[\mbox{O\,{\sc ii}}]}

\def\Lya{Ly$\alpha$}
\def\Ha{H$\alpha$}
\def\Hb{H$\beta$}

\def\XiIon{$\xi_{\rm ion}$}
\def\BetaUV{$\beta_{\rm UV}$}
\def\MUV{$M_{\rm UV}$}
\def\Mstar{$M_{\rm *}$}

\begin{document}

    \title{Directly Measured Evidence for the Ionizing Production Efficiency of Galaxies at $0.5 < z < 2.4$: Increased Efficiency in Low-Mass, Blue-UV Galaxies}

%%%%%%%%%%%%%%%%%%%%%%%%%%%%%%%%%%%%%%%%
% Please do not include ORCIDs next to author names.
% Only ORCIDs authenticated by individual authors in EDP Sciences editorial system will be taken into account.
% ORCIDs included here will be removed.
%%%%%%%%%%%%%%%%%%%%%%%%%%%%%%%%%%%%%%%%

\author{
    Keunho J. Kim
    \inst{1}\corrauth{keunho11@ipac.caltech.edu}\orcidlink{0000-0001-6505-0293}
    \and
    Anahita Alavi
    \inst{1}\email{anahita@ipac.caltech.edu}\orcidlink{0000-0002-8630-6435}
    \and
    Peter J. Watson    \inst{2}\email{peter.watson@inaf.it}\orcidlink{0000-0003-3108-0624}
    \and
    Faezeh Manesh
    \inst{3}\email{faezehsadat.akhlaghimanesh@email.ucr.edu}\orcidlink{0009-0008-4976-3216}
    \and
    James Colbert
    \inst{1}\email{colbert@ipac.caltech.edu}\orcidlink{0000-0001-6482-3020}
    \and
    Gilbert D. Illingworth
    \inst{4}\email{gillingw@ucsc.edu}
    \and
    Daniel Magee
    \inst{4}\email{dmagee@ucsc.edu}
    \and
    Vihang Mehta
    \inst{1}\email{vmehta@ipac.caltech.edu}\orcidlink{0000-0001-7166-6035}
    \and
    Takahiro Morishita
    \inst{5}\email{morishita@astr.tohoku.ac.jp}\orcidlink{0000-0002-8512-1404}
    \and
    Kalina V. Nedkova
    \inst{1}\email{knedkova@ipac.caltech.edu}\orcidlink{0000-0001-5294-8002}
    \and
    Zahra Sattari
    \inst{1}\email{zsattari@ipac.caltech.edu}\orcidlink{0000-0002-0364-1159}
    \and
    Brian Siana
    \inst{3}\email{brian.siana@ucr.edu}\orcidlink{0000-0002-4935-9511}
    \and
    Harry Teplitz
    \inst{1}\email{hit@ipac.caltech.edu}\orcidlink{0000-0002-7064-5424}
    \and
    Xin Wang
    \inst{6,7,8}\email{xwang@ucas.ac.cn}\orcidlink{0000-0002-9373-3865}
}

\institute{
    IPAC, California Institute of Technology, 1200 E. California Boulevard, Pasadena, CA 91125, USA
    \and
    INAF -- Osservatorio Astronomico di Padova, Vicolo Osservatorio 5, 35122 Padova, Italy
    \and  
    University of California, Los Angeles, Department of Physics and Astronomy, 430 Portola Plaza, Los Angeles, CA 90095, USA
    \and
    Department of Astronomy and Astrophysics, UCO/Lick Observatory, University of California, Santa Cruz, CA 95064, USA
    \and 
    Astronomical Institute, Tohoku University, 6-3 Aramaki, Aoba-ku, Sendai 980-8578, Japan
    \and
   School of Astronomy and Space Science, University of Chinese Academy of Sciences (UCAS), Beijing 100049, China
    \and
    National Astronomical Observatories, Chinese Academy of Sciences, Beijing 100101, China
    \and
    Institute for Frontiers in Astronomy and Astrophysics, Beijing Normal University, Beijing 102206, China
}

    \date{}

    \abstract{
The ionizing production efficiency ($\xi_{\rm ion}$) of galaxies is a key parameter for constraining the timeline of cosmic reionization.
Extending previous analyses to low-mass galaxies down to log(\Mstar /$M_{\odot} \approx 7$) and \MUV\ $\approx -16.5$ using gravitational lensing combined with deep observations for secure UV and H$\alpha$ luminosities, we directly measure $\xi_{\rm ion}$ for a sample of 144 galaxies at $0.5 < z < 2.4$ from the GLASS-JWST ERS program. 
Notably, the JWST grism spectroscopy sample covers more comprehensive galaxy populations with minimal sample selection criteria, unlike pre-selected or narrow-band selected spectroscopic samples.
We find median $\log(\xi_{\rm ion}/[\rm{Hz\ erg^{-1}}])$ of $24.95 \pm 0.42$ and $25.23 \pm 0.38$ for our low-$z$ ($0.5 < z < 1.5$) and high-$z$ ($1.5 < z < 2.4$) subsamples, respectively, showing a redshift evolution of $\xi_{\rm ion}$, consistent with other studies within the population scatters.
We also find a significant anti-correlation ($\approx 3\sigma$) between $\xi_{\rm ion}$ and UV-continuum slope ($\beta_{\rm UV}$) such that bluer ($\beta_{\rm UV} \lesssim -2$) galaxies tend to have higher $\xi_{\rm ion}$. This trend is likely due to the combined effects of starburst and dust. 
Spanning a wide parameter space ($7 \lesssim \log(M_{\rm *}/M_{\odot}) \lesssim 9.5$ and $-21 \lesssim M_{\rm UV} \lesssim -16.5$), we also find a gradual increase in $\xi_{\rm ion}$ toward lower-masses, fainter luminosities in our Cosmic Noon subsample.
Furthermore, another finding is a clear positive correlation between $\xi_{\rm ion}$ and the distance from the star forming main sequence, suggesting that recent starbursts increase $\xi_{\rm ion}$.
Our results provide further evidence for faint galaxies playing a key role in cosmic reionization.
    }


    \titlerunning{$\xi_{\rm ion}$ of Dwarf Galaxies at $0.5 < z < 2.4$}
    \authorrunning{Keunho J. Kim et al.}

    \maketitle
    \nolinenumbers

%%%%%%%%%%%%%%%%%%%%%%%%%%%%%%%%%%%%%%%%%%%%%%%%%%%%%%%%%%%%%%
\section{Introduction} \label{sec:intro}
The epoch of reionization (EoR) marks the period during which hydrogen in the intergalactic medium (IGM) evolved from a predominantly neutral state to an ionized one. Observational constraints from the ultraviolet absorption spectra of high-redshift quasars indicate that this transition was largely completed by $z\sim 5.5-6$ \citep{Fan2006, Becker2021, Bosman2022, Zhu2022}. Since the comoving number density of luminous quasars rises substantially only after this epoch \citep[e.g.,][]{Shen2020}, quasars alone are unlikely to have supplied the bulk of the ionizing photon budget required for reionization. Instead, the consensus view is that ionizing radiation from young, massive stars in early star-forming galaxies played the dominant role in driving the reionization process \citep[e.g.,][]{Robertson2015, Atek2024}.

Despite the transformative impact of JWST on studies of the high-redshift galaxies, substantial uncertainties persist regarding the total ionizing photon emissivity contributed by star-forming galaxies over cosmic time. The ionizing emissivity of galaxies is commonly parameterized by three key quantities: the comoving UV luminosity density (equivalently, the UV luminosity function (UVLF), the $\rho_{\mathrm{UV}}$), the ionizing photon production efficiency (\XiIon ), and the fraction of Lyman continuum (LyC) photons that escape into the intergalactic medium, ($f_{\mathrm{esc}}^{\mathrm{LyC}}$) \citep{Robertson2015}.

On $\rho_{\mathrm{UV}}$, recent JWST observations have significantly improved constraints on it, deep into the reionization era, extending measurements to $z \sim 8-13$ \citep[e.g.,][]{Donnan2023, Harikane2023, Leung2023, Atek2026}, although the faint-end slope of the UVLF, particularly at ($z > 10$), remains poorly constrained and continues to be a major source of uncertainty in estimates of the cosmic ionizing budget \citep[e.g.,][]{Bouwens2023}.
$f_{\mathrm{esc}}^{\mathrm{LyC}}$, unlike $\rho_{\mathrm{UV}}$ and \XiIon, cannot be directly constrained at $z > 4$ because IGM still strongly attenuates LyC photons \citep[e.g.,][]{Madau1995, Inoue2014}. As a result, it must be calibrated using observations of lower-redshift $z \lesssim 4$ galaxies \citep[e.g.,][]{Izotov2016a, Izotov2016b, Vanzella2016, Rutkowski2016, Rutkowski2017,  Steidel2018, Izotov2018a, Izotov2018b, Rivera-Thorsen2019,  Flury2022, Pahl2023, Kim2023, Wang2025}.

\XiIon , the focus of this study, quantifies the number of ionizing photons produced by massive OB stars per unit non-ionizing UV luminosity. Mathematically, it is defined as the ratio of the ionizing photon production rate to the non-ionizing UV luminosity (typically measured at (1500 $\angstrom$, see Equation \ref{eq1}).
While ionizing photons are generated almost exclusively by massive OB stars, the non-ionizing UV luminosity is produced from \textit{both} these stars and longer-lived, later-type stars.
As a result, \XiIon\ is sensitive to recent, bursty star formation activity in galaxies. 
This means that \XiIon\ serves not only as one of the key parameters in determining the ionizing emissivity that drives cosmic reionization, but also as an important probe of the star formation histories of galaxies \citep{Izotov2017, Shivaei2018, Emami2019, Emami2020, Atek2022}.

Numerous studies have investigated \XiIon\ across a wide range of cosmic time ($0 \lesssim z \lesssim 8$); \citealt{Bouwens2016, Izotov2017, Matthee2017, Shivaei2018,  Lam2019, Emami2020,Castellano2023, Atek2022, Atek2024, Simmonds2024a, Simmonds2024b, Pahl2025, Llerena2025}). These works have revealed both the diverse properties of \XiIon\ and a substantial intrinsic scatter—reaching nearly an order of magnitude in some cases—around the canonical value of log \XiIon [$\rm{Hz \  erg^{-1}}$] of $25.2-25.3$ commonly adopted in standard reionization models \citep{Madau1995, Robertson2013}.

Previous studies have also provided important insights into the redshift evolution of \XiIon\ and its dependence (or weak/no dependence) on various galaxy properties, such as stellar mass, UV luminosity, ionization state, gas-phase metallicity, and compact morphology. 
However, most of these studies—except for \cite{Atek2022}, which utilized HST grism spectroscopy—have relied on samples selected using specific observational criteria. These include pre-selected spectroscopic samples \citep[e.g.,][]{Pahl2025}, narrow- or medium-band imaging surveys targeting particular emission-line populations such as \Lya\ emitters \citep[e.g.,][]{Simmonds2024a, Ning2026}, \Ha\ emitters \citep{Matthee2017}, or \OIII\ emitters \citep{Tang2019}, as well as broadband-imaging-based \Ha\ measurements used to infer \XiIon\ \citep{Lam2019}. The latter approach is particularly sensitive to uncertainties in continuum-level estimates derived from SED fitting. 
As a result, these selection methods may limit our ability to fully characterize the \XiIon\ properties of the general galaxy population. In addition, most previous studies have focused on relatively UV-bright ($M_{\mathrm{UV}} \lesssim -18$) and/or massive ($\log (M_\star/M_\odot) \gtrsim 8$) galaxies \citep[e.g.,][]{Atek2022}.

In this context, the goal of this study is to investigate the less well-constrained parameter space of \XiIon\ by extending previous analyses to fainter, lower-mass dwarf galaxies, reaching down to ($M_{\mathrm{UV}} \simeq -16$) and ($\log (M_\star/M_\odot) \simeq 7$).
To achieve this, we leverage the strong gravitational lensing effect by targeting galaxies lensed by the Abell 2744 cluster, together with deep HST imaging and deep JWST grism spectroscopy from archival data. 
Importantly, the use of grism spectroscopy enables a relatively unbiased sample selection compared to the methods discussed above, allowing us to probe a more representative galaxy population. In addition, our study extends the redshift baseline down to ($z \sim 0.5$).

This paper is organized as follows: Section \ref{sec:sample selection and analysis} describes the observational data, our galaxy sample and measurements procedures for \XiIon\ and other galaxy properties analysed in this study. 
In Section \ref{sec:results}, we present our results.
We discuss the redshift evolution of \XiIon\ and its dependence on UV-continuum slope, UV lumionsity, stellar mass. We also discuss bursty star formation as a key driver for \XiIon\ in Section \ref{sec:discussion}.
We summarize our conclusions in Section \ref{sec:summary}. 
Throughout this paper, we adopt the AB magnitude system and the $\Lambda$CDM cosmology of ($H_{0}$, $\Omega_{m}$, $\Omega_{\Lambda}$) = (70 $\rm{kms^{-1}}$ $\rm{Mpc^{-1}}$, 0.3, 0.7).

%===================Section 2=======================
\section{Sample Selection and Data Analysis} \label{sec:sample selection and analysis}
%====================Section 2.1======================
\subsection{Data} \label{subsec:data}

%-=-=-=-Section 2.1.1 Spectroscopic data -=-=-=-=
\subsubsection{Spectroscopic Data} \label{subsubsec:spectroscopic data}
We use public observations of the Abell 2744 galaxy cluster ($z=0.3058$, \citealt{Foex2017}) to construct our sample of strongly lensed galaxies at $0.5 \lesssim z \lesssim 2.4$ (Section \ref{subsec:sample selection}). Specifically, the spectroscopic observations were obtained through the GLASS-JWST Early Release Science (ERS) program (DD-ERS-1324; PI: T. Treu). 
This program surveyed the central (130'' $\times$ 130'') region of the cluster using the GR150C and GR150R grisms in the NIRISS wide-field slitless spectroscopy (WFSS) mode \citep{Treu2022}. 
Observation took place on June 28–29, 2022, and July 7, 2023, resulting in a total exposure time of 18.1 hours. 
Complementary direct imaging was also acquired with the NIRISS F115W, F150W, and F200W filters, with a combined exposure of 2.36 hours. 
The observational setup delivers low-resolution spectra (R $\sim 150$) across the $1.0-2.2 \ \mu$m wavelength range, allowing the identification of \Ha\ emission lines in galaxies spanning redshifts ($0.5 \lesssim z \lesssim 2.4$) \citep[e.g.,][]{Boyett2022, He2024, Acharyya2025, Watson2025}.

We adopt redshifts and \Ha\ flux measurements (and \Hb\ for a subsample) from the public grism catalog presented by \cite{Watson2025}. In that work, the authors processed the grism data for the cluster field using the {\tt\string GRIZLI} software \citep{Brammer2019} and derived galaxy redshifts and emission-line fluxes, including \Ha . We refer the reader to \cite{Watson2025} for further details about the grism catalog.

%-=-=-=-Section 2.1.2 Photoemtric data -=-=-=-=
\subsubsection{Photometric Data} \label{subsubsec:photometric data}
For rest-frame UV photometry, we use HST/WFC3 UVIS F275W and F336W imaging (PID: 13389, PI: B. Siana).
As described in \cite{Alavi2016}, the observations reach a depth of 8 orbits in each filter, corresponding to 5$\sigma$ limiting magnitudes of 27.8 and 28.2 in F275W and F336W, respectively, measured within a 0.2$''$-radius aperture. In addition, we use the public photometric catalog for Abell 2744 from the HFF-DeepSpace catalog of \cite{Shipley2018}, from which we adopt ACS/WFC photometry in the F435W, F606W, and F814W filters.
To ensure consistency with the HFF-DeepSpace catalog, we perform our own photometry on the UVIS F275W and F336W data, using SExtractor \citep{1996A&AS..117..393B}.
We corrected for Galactic foreground extinction using the SFD98 
$E(B-V)$ values \citep{Schlegel1998} the \cite{Cardelli1989} extinction law.
Our approach follows methods similar to those used in the UVUDF catalog \citep{Rafelski2015} and the UVCANDELS catalogs \citep{Sun2024,Mehta2024}.

Specifically, rather than following the conventional approach of performing PSF-matched photometry using isophotes defined in the band with the largest PSF—typically F160W for HST imaging—we define isophotes on the native-resolution F435W image and use them to measure fluxes from the native-resolution F275W and F336W images (i.e., without PSF convolution). We then apply a correction term to account for aperture and PSF differences, placing these measurements on the same scale as the F160W isophote-based photometry.
This strategy produces apertures that more closely trace the UV light distribution and therefore yields higher S/N in the UV fluxes. To maintain consistency with the HFF-DeepSpace catalog, the F435W-defined apertures are linked back to the F160W isophotes used in that catalog.
This strategy is similar to the ``VtoH'' segmentation-map photometry described by \cite{Sun2024} with one main difference: we use the F435W image as the pivot image, whereas \cite{Sun2024} used the F606W image instead. We refer the reader to Section 2 of \cite{Sun2024} and Section 2.3 of \cite{Mehta2024} for further details.

\subsection{Sample Selection} \label{subsec:sample selection}
One of the key novelties of our analysis is that there is no pre-selection bias (Table \ref{tab1}) based on grism spectroscopy, compared to pre-selected targeted spectroscopic or narrow-band-imaging samples. This approach allows us to probe a more comprehensive population of galaxies.
Furthermore, by targeting a lensing galaxy cluster, our sample includes \textit{intrinsically} faint, low-mass galaxies that are strongly magnified and would otherwise fall below the detection threshold.

%=====================Figure 1 M_UV vs. Redshift ======================
%% The "ht!" tells LaTeX to put the figure "here" first, at the "top" next
%% and to override the normal way of calculating a float position.
%% The asterisk after "figure" tells the compiler to span multiple columns
%% if a two column style is selected.
\begin{figure}[t!]
\includegraphics[width=1\linewidth]{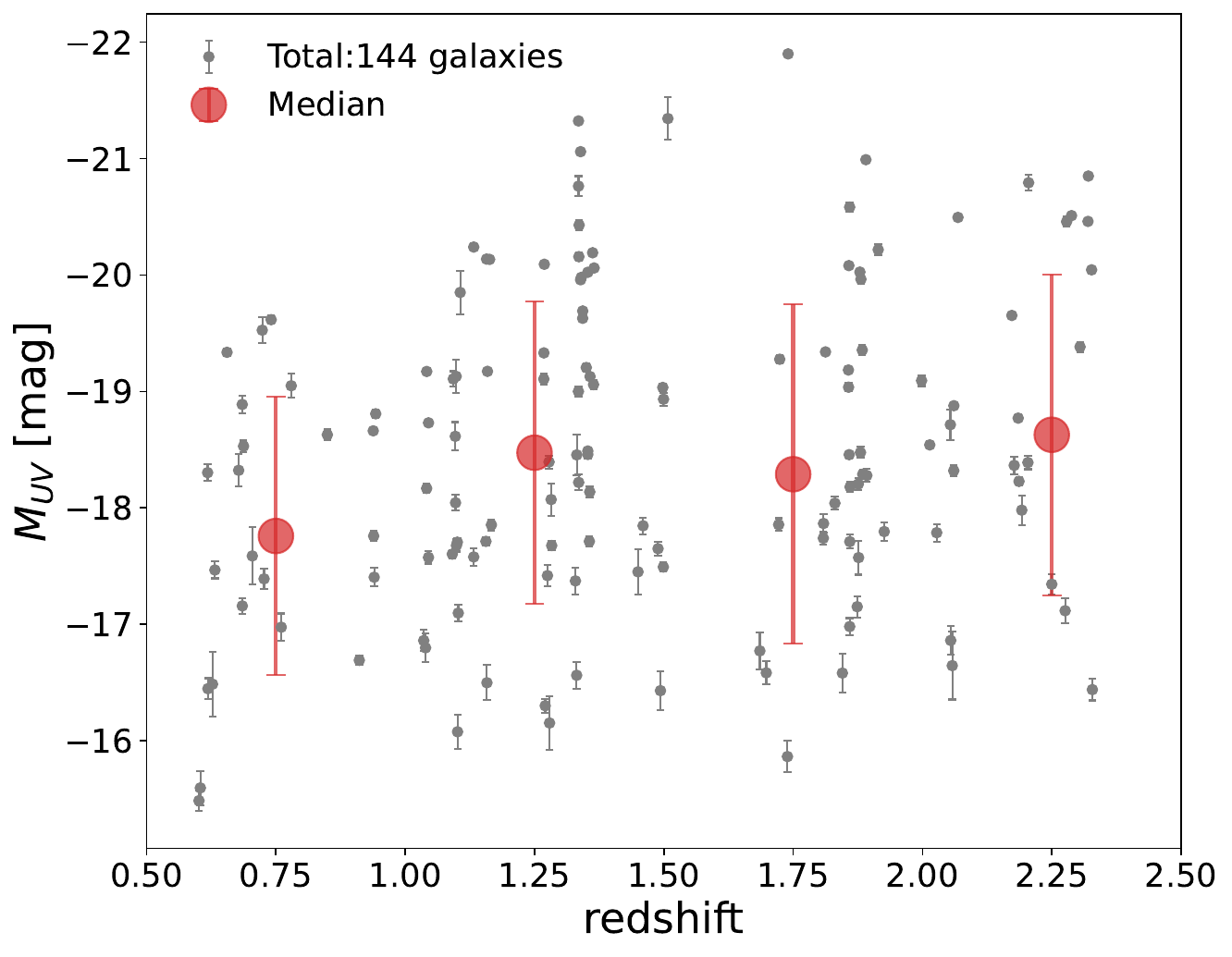}
\caption{UV luminosity (lensing magnification corrected) vs. redshift of our sample galaxies. The red data points are the running  median $M_{\rm UV}$ of sample galaxies binned by 0.5 redshift range bins. The associated error bars represent the $1\sigma$ standard deviation within each bin.
}
\label{fig1_M_UV_vs_redshift}
\end{figure}

To construct our sample, we first cross-match our F275W- and F336W-augmented photometry catalog (Section \ref{subsec:data}) with the grism catalog using R.A. and Dec., adopting a matching radius of 0.5$''$. From the resulting catalog, we select galaxies that satisfy three criteria: (1) a secure detection of the UV continuum ($> 3 \sigma$), (2) a secure detection of \Ha\ emission ($> 3 \sigma$)\footnote{We confirmed that applying the \Ha\ SNR cut removes 15 out of 162 galaxies. These excluded galaxies are primarily concentrated in specific redshift bins where the \Ha\ line falls near the edges of the grism detector. Also, the excluded galaxies show no dependence on stellar mass.}, and (3) a secure grism redshift.
For redshift quality, we adopt the flagging scheme of \cite{Watson2025}, in which a flag value of ``4'' denotes a ``secure'' redshift based on visual inspection by multiple authors following {\tt\string GRIZLI} redshift fitting. 
Specifically, the ``secure'' redshift indicates that the redshift is determined based either on multiple line detections or on a strong line detection that is consistent with the photometric redshift (See Section 3.6 of \cite{Watson2025} for further details).
In total, 147 galaxies meet these criteria.
Additionally, we remove three galaxies from the sample. One of them (grism catalogue ID 321) is a previously known AGN with an associated X-ray point source \citep{Watson2025}. The other two (IDs 458 and 998) are two of the three multiple images (IDs 380, 458, and 998) identified in the recent strong-lensing model and multiple-image catalogue of \cite{Bergamini2023}. We retain only galaxy ID 998 because it has the highest lensing magnification among the three.
Table \ref{tab1} summarizes the sample selection criteria.

Given the wavelength coverage of the NIRISS F115W, F150W, and F200W filters ($1-2.2 \ \mu m$), together with the requirement of \Ha\ detection, the resulting redshift range of our sample is $0.5 \lesssim z \lesssim 2.4$. 
Figure \ref{fig1_M_UV_vs_redshift} shows the lensing-magnification-corrected UV luminosities of our sample galaxies as a function of redshift.
Aside from the lowest-redshift bin ($z \lesssim 0.8$), which has a slightly fainter median $M_{\rm UV}$ than the higher-redshift bins (\MUV $=-17.8$. vs. $-18.5$), the sample exhibits a broadly similar $M_{\rm UV}$ distribution across the redshift range of interest, $0.5 \lesssim z \lesssim 2.4$.

%============Table 1===============
\begin{table*}
\caption{Sample Selection Criteria}
\label{tab1}
\centering
\begin{tabular}{ll}
\hline\hline
Criterion & Explanation \\
\hline
SNR (UV-continuum) $\geq 3$ 
& Secure detection of the rest-frame ($\sim 1500 \ \AA$) UV-continuum from HST photometry \\

SNR (H$\alpha$) $\geq 3$ 
& Secure detection of H$\alpha$ from JWST/NIRISS grism from \cite{Watson2025} \\

$z_{\rm flag} = 4$ 
& Secure redshift based on the redshift-quality flag scheme of \cite{Watson2025} \tablefootmark{a} \\
\hline
Total number 
& 144 sample galaxies \tablefootmark{b} \\
\hline
\end{tabular}

\tablefoot{
\tablefoottext{a}{The quality flagging is performed based on a two-stage visual inspection of the grism data, including the removal of low-quality observations, cases where the dispersed spectrum is truncated by the detector edge, and instances of over- or under-subtraction of contamination. We refer the reader to Sections 3.6 and 4.2 of \cite{Watson2025} for further details.}
\tablefoottext{b}{Applying the three sample selection criteria, we initially selected 147 galaxies. We then removed three galaxies: one is a previously known AGN with an X-ray point-source detection \citep{Watson2025, Watson2026}, while the other two are multiple lensed images of the same galaxy (see Section \ref{subsec:sample selection} for further details).}
}
\end{table*}

%=====================Figure 2 Grism example======================
%% The "ht!" tells LaTeX to put the figure "here" first, at the "top" next
%% and to override the normal way of calculating a float position.
%% The asterisk after "figure" tells the compiler to span multiple columns
%% if a two column style is selected.
\begin{figure*}[ht!]
\includegraphics[width=0.9\linewidth]{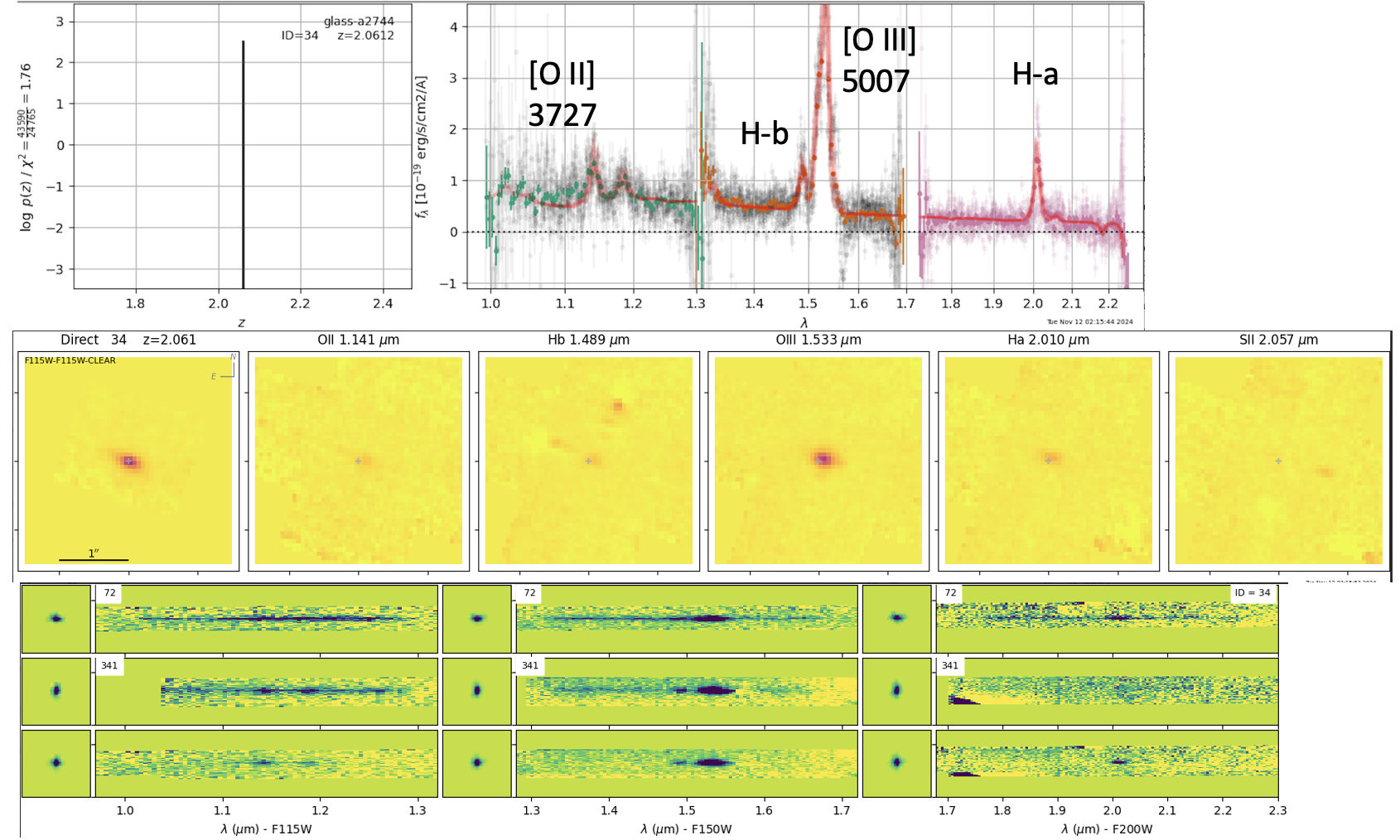}
\caption{An example of NIRISS grism spectroscopy for a sample galaxy at \(z = 2.0612\). \textit{Top panel:} The redshift probability density function (left) and the extracted 1D grism spectrum (right). Several prominent emission lines are detected at wavelengths consistent with the inferred redshift. \textit{Middle panel:} The emission-line map, illustrating the spatial distribution of the emission-line flux.\textit{Bottom panel:} The corresponding 2D grism-dispersed spectrum of the galaxy. The top two panels show spectra at two different position angles, while the bottom panel shows the stacked, continuum-subtracted spectrum. (Section \ref{subsubsec:spectroscopic data}).
}
\label{fig2_grism_example}
\end{figure*}
%===========================================

%==============Section 2.3====================
\subsection{UV Luminosity ($L_{\rm UV}$) and UV-continuum Slope ($\beta_{\rm UV}$) Measurements} \label{subsec:uv_lum_measurement}
%We measure the UV luminosity ($L_{\rm UV}$) of our sample galaxies using the WFC3/UVIS F275W- and F336W-augmented DeepSpace catalog described in Section \ref{subsec:data}. 
Depending on the galaxy redshift bin, we use the following filters to estimate the rest-frame $\sim 1500 \ \angstrom$ UV luminosity: F275W for  $0.5 < z < 0.8$, F336W for $0.8 < z < 1.4$, F435W for $1.4 < z < 1.9$, and F606W for $1.9 < z < 2.5$.
We correct the measured $L_{\rm UV}$ for stellar dust attenuation by deriving the UV continuum slope $\beta_{\rm UV}$ (where $f_\lambda \propto \lambda^{\beta_{\rm UV}}$), and adopting the SMC extinction curve from \cite{Gordon2003}. 
Specifically, we adopt the $\beta$–$E(B-V)$ relation for the SMC dust curve using the prescription presented by \cite{Reddy2018beta_EBV}, where the authors derived the relation $\beta_{\rm UV} = -2.616 + 11.259 \ \times \ E(B-V)$ based on a sample of $z \sim 2$ galaxies.
We also correct $L_{\rm UV}$ for lensing magnification ($\mu$) by dividing it by $\mu$. We adopt lens model of \cite{Jauzac2015} from the Clusters As TelescopeS (CATS) collaboration (Co-PIs J.-P. Kneib and P. Natarajan) which is based on the Lenstool software \citep{Jullo2007}.

For the $\beta_{\rm UV}$ measurements, we select filter combinations based on redshift to ensure that strong emission lines (notably \Lya ) are excluded and that the rest-frame wavelengths remain blueward of $\sim 2500 \angstrom$ \citep{Calzetti1994}.
Specifically, we use: F275W and F336W for $0.6 < z < 0.8$; F336W and F435W for $0.8 < z < 1.4$; F435W and F606W for $1.4 < z < 1.9$; and F606W and F814W for $1.9 < z < 2.4$. Also, for the $\beta_{\rm UV}$ fitting, we adopt the following pivot wavelengths for each filter: 2706 $\angstrom$ (F275W), 3355 $\angstrom$ (F336W), 4327 $\angstrom$ (F435W), 5922 $\angstrom$ (F606W), and 8059 $\angstrom$ (F814W).

%==============Section 2.3====================
\subsection{H$\alpha$ Luminosity ($L_{\rm H\alpha}$)} \label{subsec:Ha measurements}
We use the \Ha\ flux measurements from JWST/NIRISS grism spectroscopy presented by \cite{Watson2025}.
%We use the \Ha\ flux measured from \cite{Watson2025}, based on JWST/NIRISS grism spectroscopy, to derive the intrinsic \Ha\ luminosity ($L_{\rm H\alpha}$). 
%We apply the following corrections.
To calculate the intrinsic \Ha\ luminosity ($L_{\rm H\alpha}$), we apply the following corrections.
First, we correct for \NII\ contamination, since the NIRISS grism spectral resolution ($R \sim 150$) is insufficient to resolve the \NII\ emission lines adjacent to \Ha .
We adopt the correction values for \NII /(\NII\ $+$ \Ha ) from \cite{Faisst2018}, derived for galaxies over $0 < z < 2.7$, a range comparable to that of our sample. These correction factors range from 0.04 to 0.17 and are small with a median of 0.06 of our sample galaxies, depending on the stellar mass and redshift of each galaxy.

Secondly, we correct for nebular dust attenuation using the Balmer decrement, with the corresponding Balmer optical depth defined as $\tau_{\rm B} \equiv \rm{ln}((H\alpha/H\beta)/2.86)$. Here, 2.86 is adopted as the intrinsic \Ha /\Hb \ line ratio in the absence of dust, under the Case B recombination assumption with a temperature $T = 10^{4}$ K and an electron density $n_{\rm e} = 10^{2} \ \rm{cm^{-3}}$ \citep{Osterbrock2006}.
For the majority of our sample ($\sim 70 \%$, 98 out of 144 galaxies), \Hb\ is detected in the grism data, and we use the measured \Hb\ to estimate the Balmer decrement.
For 14 galaxies in the sample, \Hb\ is formally detected, but the measured fluxes are negative. For these galaxies, we adopt the $3\sigma$ measurement uncertainty as an upper limit on the \Hb\ flux when computing the Balmer decrement.

The remaining 32 galaxies lack \Hb , either because the grism wavelength coverage ($1-2.2 \mu m$) does not include \Hb\ at the low-redshift end of our sample ($z \lesssim 1.05$), or due to the detector gap at $\sim 1.3 \mu m$ between the F115W and F150W filters, where reliable line detection is not possible.
For these galaxies, we adopt the empirical relation between $\tau_{\rm B}$ and $\beta_{\rm UV}$ from \cite{Alavi2025}, where it is parameterized as: $\tau_{\rm B} = (\beta_{\rm UV} + 2.65)/(6.3)$.

Using the corrected \Ha\ flux, we derive $L_{\rm H\alpha}$ and correct it for lensing magnification in the same manner as for $L_{\rm UV}$.

%==============Section 2.5====================
\subsection{Ionizing Photon Production Efficiency ($\xi_{\rm ion}$)}
The ionizing photon production efficiency, $\xi_{\rm ion}$, is defined as the number of ionizing photons produced per unit non-ionizing UV luminosity (typically at $1500 \ \angstrom$): 

%-=-=-=-=-=-=Eq. 1-=-=-=-=-=
\begin{equation} \label{eq1}
\xi_{\rm ion} \ = \ \frac{N(\rm{H^{0}})}{L_{\rm UV}} \ [\rm{erg^{-1}} \ Hz]
\end{equation}
%-=-=-=-=-=-=-=-=-=-=-=-=-=-
, where $N(\rm{H^{0}}) \ [s^{-1}]$ is the ionizing photon production rate and $L_{\rm UV}$ is the non-ionizing UV luminosity. 
We measure $\xi_{\rm ion}$ by using the intrinsic $L_{\rm H\alpha}$ (Section \ref{subsec:Ha measurements}) and $L_{\rm UV}$ (Section \ref{subsec:uv_lum_measurement}) derived for our sample galaxies.
Following the commonly adopted methods in the literature and assuming Case B recombination, we derive $N(\rm{H^{0}})$ using the relation from \cite{Leitherer1995}: 

%-=-=-=-=-=-=Eq. 2-=-=-=-=-=
\begin{equation} \label{eq2}
N(\rm{H^{0}}) \ [s^{-1}] = \frac{1}{1.36} \times 10^{12} \ \textit{L}_{\rm H\alpha}[erg \ s^{-1}]
\end{equation}
%-=-=-=-=-=-=-=-=-=-=-=-=-=-

%================Section 3. Results===============
\section{Results} \label{sec:results}
\subsection{$\xi_{\rm ion}$ Distribution and Its Redshift Dependence at $0.5 < z < 2.4$} \label{subsec:xi_ion_distribution}
\begin{figure}[t!]
\includegraphics[width=1\linewidth]{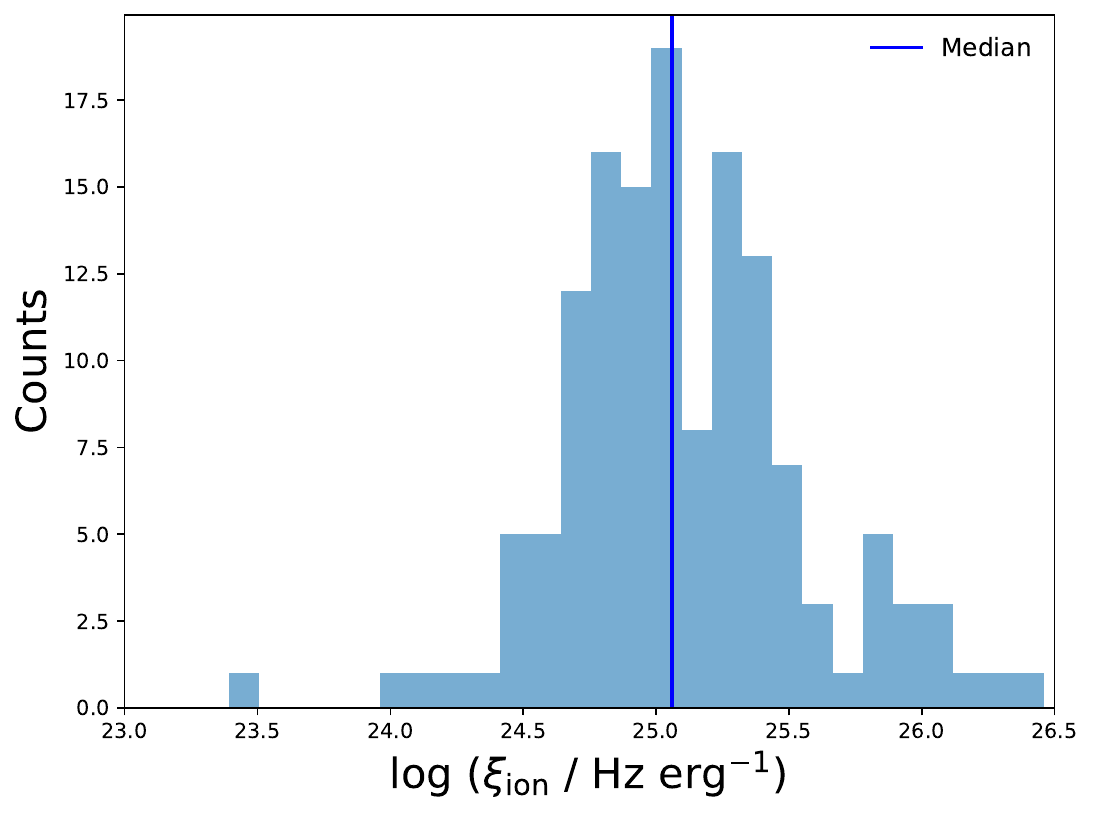}
\caption{Distribution of $\xi_{ion}$ for our sample galaxies at $0.5 \lesssim z \lesssim 2.4$, showing a population median of $\log(\xi_{\rm ion}/{\rm Hz \ erg^{-1}}) = 25.06 \pm 0.43$. The blue vertical line indicates the median value (Section \ref{subsec:xi_ion_distribution}).
}
\label{fig3_Xi_ion_distribution}
\end{figure}

Figure \ref{fig3_Xi_ion_distribution} shows the \XiIon\ distribution of our sample galaxies. The sample exhibits a broad distribution in \XiIon\, with a $3\sigma$-clipped median of $\log \ (\xi_{\rm ion}/{\rm erg^{-1}  Hz}) = 25.06 \pm 0.43$. 
The uncertainties are estimated via Monte Carlo simulations, in which \XiIon\ for individual galaxies is perturbed according to their measurement uncertainties and the median is recomputed 10,000 times. This median is comparable to the canonical value of $\log \ (\xi_{\rm ion}/{\rm Hz \ erg^{-1}}) = 25.2$ commonly assumed in reionization models, within the observed population scatter \citep[e.g.,][]{Robertson2013, Bouwens2015}.
To investigate potential redshift dependence, we divide the sample into low-redshift ($0.5 < z < 1.5$) and high-redshift ($1.5 < z < 2.4$) bins. 
We find median values of log \XiIon\ $=24.96 \pm 0.42$ and log \XiIon\ $=25.23 \pm 0.38$ for the low- and high-redshift bins, respectively.

%=====================Figure 3 Xi_ion distribution======================
%% The "ht!" tells LaTeX to put the figure "here" first, at the "top" next
%% and to override the normal way of calculating a float position.
%% The asterisk after "figure" tells the compiler to span multiple columns
%% if a two column style is selected.
%===========================================

In addition to the median ($\xi_{\rm ion}$) values of our sample galaxies, which represent the properties of \textit{typical} galaxies, we also estimate the \(L_{\rm UV}\)-weighted \(\xi_{\rm ion}\). This is defined as the ratio of the \textit{total} H\(\alpha\) luminosity to the \textit{total} UV luminosity of the sample, i.e.,
\begin{equation}
\frac{\sum_i L_{\rm H\alpha,i}}{\sum_i L_{\rm UV,i}}.
\end{equation}
This approach effectively provides an \(L_{\rm UV}\)-weighted measure of \(\xi_{\rm ion}\), allowing us to quantify the total contribution of the galaxy population to reionization. We derive the associated uncertainties by propagating the measurement uncertainties in both \(L_{\rm UV}\) and \(L_{\rm H\alpha}\) using a Monte Carlo approach, in which we generate 10,000 realizations. We report the uncertainty as the 1\(\sigma\) scatter of the resulting distribution.
This method is consistent with  the ``Effective'' stacking approach of \cite{Emami2020} (see their Section 4 for further details).
For the full sample, we find
$\log \ (\xi_{\rm ion}/{\rm erg^{-1}  Hz}) = 25.31 \pm 0.004$.
For the low-$z$ subsample, we obtain
$\log \ (\xi_{\rm ion}/{\rm erg^{-1}  Hz}) = 25.33 \pm 0.006$, while for the high-$z$ subsample we measure
$\log \ (\xi_{\rm ion}/{\rm erg^{-1}  Hz}) = 25.29 \pm 0.005$.
%-=-=--=-=
These values are consistent with previous studies at similar redshifts (e.g., \citealt{Atek2022} for $0.7 < z < 1.5$ and \citealt{Matthee2017,Shivaei2018,Emami2020} for $1.4 < z < 3$).

The higher median \XiIon\ in the high-$z$ subsample compared to the low-$z$ subsample suggests a possible redshift evolution of \XiIon\ over our range of interest ($0.5 < z < 2.4$), with higher-redshift galaxies tending to exhibit larger \XiIon\ values.
This trend may be linked to more bursty star formation activity at higher redshifts, driven by shorter dynamical timescales and higher gas densities \citep[e.g.,][]{Faucher2018}. In Section \ref{sec:discussion}, we further discuss the bursty star formation nature of our sample and its connection to the \XiIon\ properties of these galaxies.

%=====================Figure 4 Xi_ion_vs_redshift======================
%% The "ht!" tells LaTeX to put the figure "here" first, at the "top" next
%% and to override the normal way of calculating a float position.
%% The asterisk after "figure" tells the compiler to span multiple columns
%% if a two column style is selected.
\begin{figure}[ht!]
\includegraphics[width=1\linewidth]{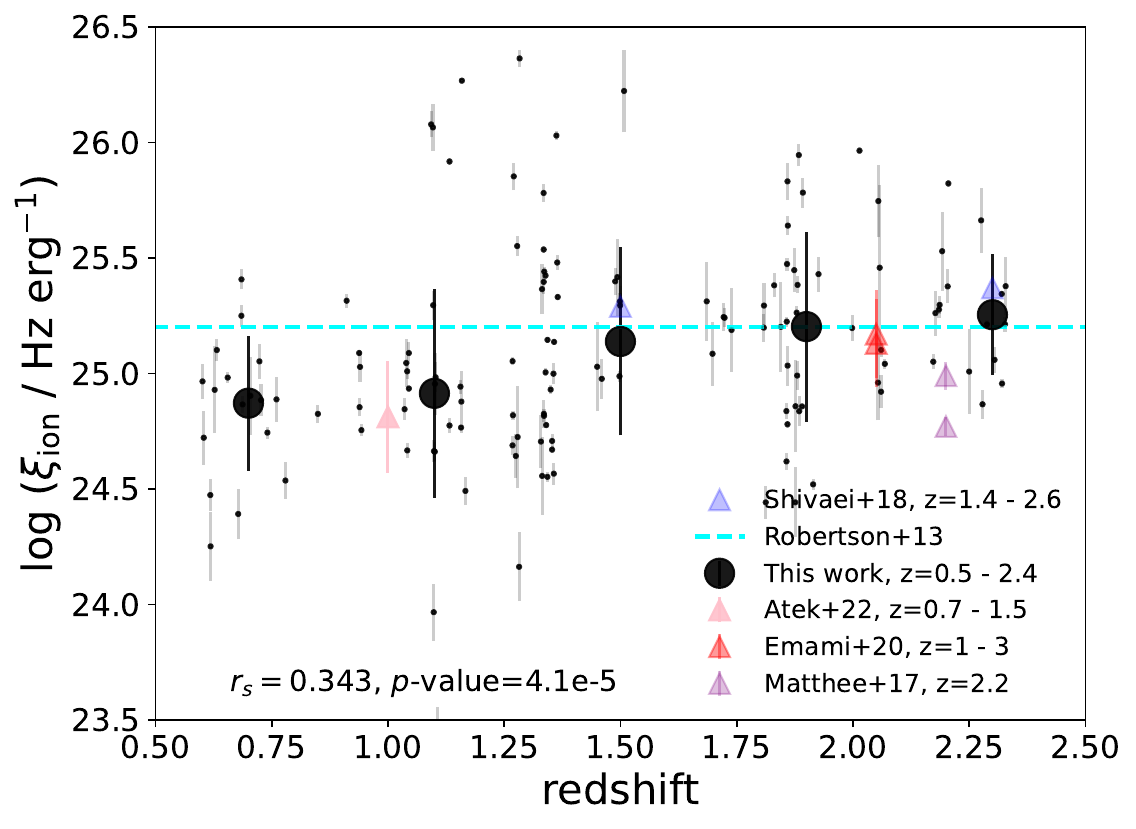}
\caption{The trends of $\xi_{ion}$ as a function of redshift over $0.5 < z < 2.4$ for our sample galaxies are shown. Small black points represent individual galaxies, while the large black points indicate the running median in redshift bins.
Literature measurements at similar redshifts are shown as triangles for comparison: red points \citep{Emami2020}, a pink point \citep{Atek2022}, and light purple points \citep{Matthee2017}.
The cyan dashed line indicates the canonical value of $\rm{log}
(\xi_{\rm ion} / {\rm Hz \ erg^{-1}}) = 25.2$ commonly adopted in reionization models \citep{Robertson2013}.
We find a statistically significant Spearman correlation between $\xi_{ion}$ and redshift ($r_{\rm s}$ = 0.343, $p$-value = $4.1 \times \rm{10^{-5}}$, 4$\sigma$), suggesting that higher-redshift galaxies tend to exhibit higher $\xi_{ion}$ within our redshift range of interest. Based on the running medians, log \XiIon\ increases by $\approx 0.4$ dex, from log \XiIon\ $\simeq$ 24.9 to 25.3 (Section \ref{subsec:xi_ion_distribution}).
}
\label{fig4_Xi_ion_vs_redshift}
\end{figure}

In Figure \ref{fig4_Xi_ion_vs_redshift}, we show the redshift evolution of \XiIon\ for our sample galaxies and compare our results with those from other studies at similar redshifts. The running medians of \XiIon , together with the Spearman correlation coefficient for the full sample ($r_{\rm S} = 0.343$, $p$-value of $4.1 \times 10^{-5}$, corresponding to $\approx 4\sigma$ significance), clearly support a trend of gradually increasing \XiIon\ with redshift over the range considered here.

At each redshift bin, both the overall \XiIon\ distribution of our sample and the median values are broadly consistent with those reported in previous studies, generally within the $1\sigma$ population scatter \citep{Matthee2017,Shivaei2018,Emami2020,Atek2022,Pahl2025}. 
In particular, \cite{Pahl2025} also reported a statistically significant positive correlation between \XiIon\ and redshift at $1.1 < z < 2.6$ ($p-$ value $= 9 \times 10^{-3}$, corresponding to $\approx 2.6\sigma$), consistent with our findings. 
Relative to previous studies in the literature, our analysis offers two key advantages: it extends the study to lower redshifts ($z \sim 0.5$) and targets an unbiased galaxy sample selected via grism spectroscopy, without the pre-selection requirements inherent to slit spectroscopy \citep[e.g.,][]{Shivaei2018,Emami2020,Pahl2025} or narrowband surveys that target specific line emitters such as \Ha -emitters (HAEs), \Lya -emitters (LAEs), or \OIII -emitters \citep[e.g.,][]{Matthee2017, Simmonds2024b}.

%================Section 3.2 Results=============
%\subsection{Trends of $\xi_{\rm ion}$ with Galaxy Properties: $\beta_{\rm UV}$, $M_{\rm UV}$ and $M_{\rm star}$} \label{subsec:3_2_results}
\subsection{Trends of $\xi_{\rm ion}$ with Galaxy Properties} \label{subsec:3_2_results}
In this Section, we investigate the dependence of \XiIon\ on galaxy properties. Across cosmic time, it has been extensively studied whether \XiIon\ varies with galaxy properties such as stellar mass, $M_{\rm UV}$, UV-continuum slope (\BetaUV ), and ionization state \citep[e.g.,][and references therein]{Bouwens2016, Matthee2017, Shivaei2018, Lam2019, Emami2020, Atek2022, Pahl2025, Llerena2025}. 
In our analysis, we specifically investigate the trends of \XiIon\ with \BetaUV\ (Section \ref{subsec:3_2_1_Xi_ion_vs_BetaUV}), $M_{\rm UV}$ (Section \ref{subsec:3_2_1_Xi_ion_vs_M_UV}), and stellar mass ($M_{\rm star}$) (Section \ref{subsec:3_2_1_Xi_ion_vs_M_star}).

%-=-=-=-=-=-=Sub-Section 3.2.1 Xi_ion vs. UV slope
\subsubsection{\XiIon\ vs. \BetaUV} \label{subsec:3_2_1_Xi_ion_vs_BetaUV}
\XiIon\ is known to be sensitive to recent burst of star formation (i.e., young starburst ages) \citep{Bouwens2016, Atek2022}, since the majority of ionizing radiation is produced by short-lived, massive OB stars \citep{Leitherer1995, Schaerer2002, Bruzual2003, Eldridge2017}. 
Similarly, \BetaUV\ is also sensitive to recent starburst (that is, starburst age), becoming redder as the stellar population ages at fixed dust content and metallicity.

%=====================Figure 5 Xi_ion_vs_UV_slope======================
%% The "ht!" tells LaTeX to put the figure "here" first, at the "top" next
%% and to override the normal way of calculating a float position.
%% The asterisk after "figure" tells the compiler to span multiple columns
%% if a two column style is selected.
\begin{figure}[h!]
\includegraphics[width=1\linewidth]{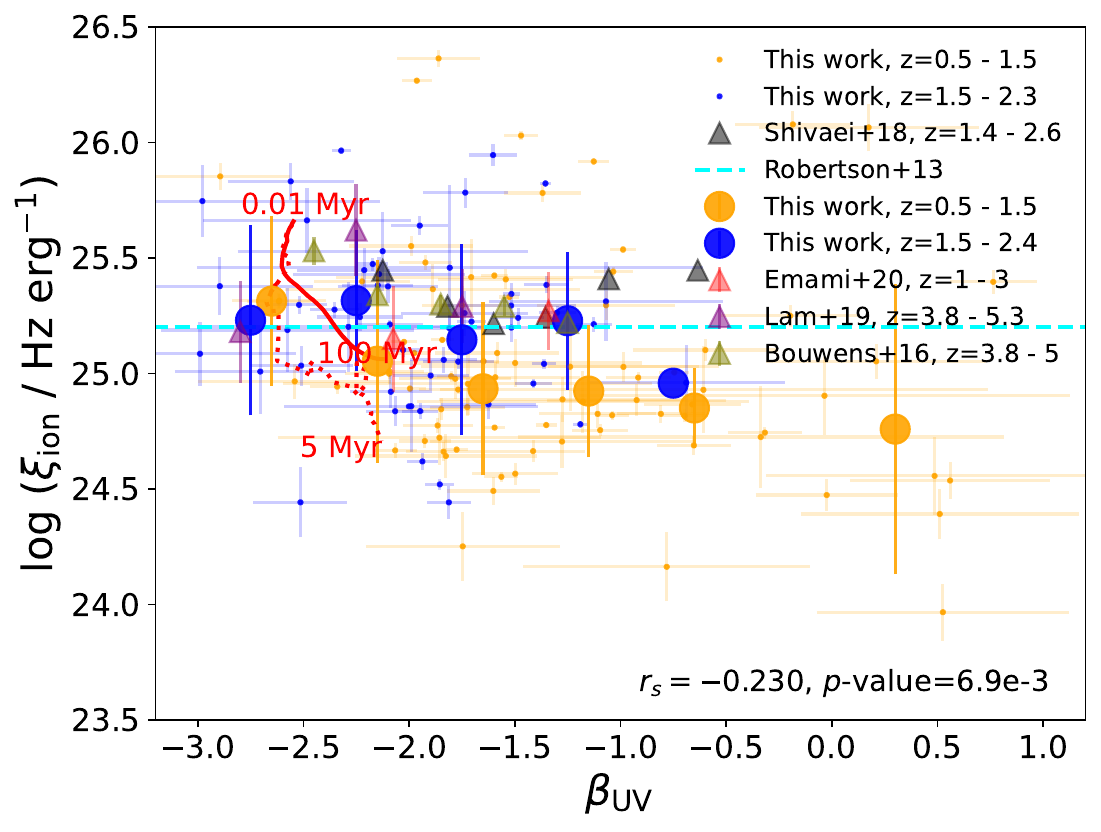}
\caption{The trends of $\xi_{ion}$ with $\beta_{\rm UV}$. The format is the same as Figure \ref{fig4_Xi_ion_vs_redshift}.
The blue and yellow points are our low-$z$ ($0.5 < z < 1.5$) and high-$z$ ($1.5 < z < 2.4$) subsamples, respectively. 
The red curves indicate the starburst model tracks from \cite{Schaerer2002} (with a metallicity of 0.4 $Z_{\odot}$), illustrating how both \XiIon\ and \BetaUV\ vary with recent starburst. The solid line corresponds to a constant star formation history, while the dotted line represents an instantanous burst.
The overall distribution, along with the running medians (large points), shows a gradual increase in \XiIon\ toward bluer \BetaUV\ values, suggesting that factors such as recent starburst activity and/or dust may contribute to the observed anti-correlation between \XiIon\ and \BetaUV\ (Section \ref{subsec:3_2_1_Xi_ion_vs_BetaUV}).
}
\label{fig5_Xi_ion_vs_UV_slope}
\end{figure}
%===========================================

In Figure \ref{fig5_Xi_ion_vs_UV_slope}, we investigate the relationship between \XiIon\ and \BetaUV\ for our sample galaxies, together with comparison samples from the literature. 
Our sample shows a gradual decrease in \XiIon\ with increasing (i.e., redder) \BetaUV , evident both in the distribution of individual galaxies (small orange and blue points) and in the corresponding running medians (large points). The trend is particularly clear for the low-$z$ subsample.
The associated $r_{\rm S}$ and $p$-value further support this trend.
It is also apparent that the high-redshift subsample (blue points) generally exhibits bluer \BetaUV\ values than the low-redshift subsample (orange points), extending to \BetaUV\ $\sim 0.5$. 

Notably, the distribution of blue \BetaUV\ (\BetaUV $\lesssim -2$) galaxies is in qualitative agreement with the starburst population model tracks (red curves), which show the evolution of \XiIon\ and \BetaUV\ with starburst age from 0.01 Myr to 100 Myr (solid line for a constant star formation history) and up to 5 Myr (dotted line for an instantaneous burst).
These tracks are taken from \cite{Schaerer2002} and assume a Salpeter IMF \citep{Salpeter1955} with an upper mass limit of 100 $M_{\odot}$ and a metallicity of 0.4 $Z_{\odot}$).
While the overlap between the distribution of the blue \BetaUV\ galaxies and the starburst model tracks suggests that recent starburst activity may play an important role in driving the high \XiIon\ and blue \BetaUV\ of these galaxies, the scatter of individual galaxies around the tracks and the presence of redder galaxies with \BetaUV\ $\gtrsim -2$ suggest that other factors, such as dust, may also contribute to the anti-correlation between \XiIon\ and \BetaUV .

When compared to literature measurements, our sample galaxies show consistent \XiIon\ values at fixed \BetaUV\ within the $1\sigma$ scatter, although the median values are typically lower. This difference is likely due to our sample including a lower-redshift, more evolved, and less burst-dominated population compared to the predominantly $z > 1$ galaxies studied in the literature \citep{Bouwens2016, Izotov2017, Shivaei2018, Prieto-Lyon2023, Castellano2023}. These studies also report an anti-correlation between \XiIon\ and \BetaUV , consistent with our findings.

%-=-=-=-=-=-=Sub-Section 3.2.2 Xi_ion vs. M_UV
\subsubsection{\XiIon\ vs. $M_{\rm UV}$} \label{subsec:3_2_1_Xi_ion_vs_M_UV}

%=====================Figure 6 Xi_ion_vs_M_UV======================
%% The "ht!" tells LaTeX to put the figure "here" first, at the "top" next
%% and to override the normal way of calculating a float position.
%% The asterisk after "figure" tells the compiler to span multiple columns
%% if a two column style is selected.
\begin{figure*}[t!]
\includegraphics[width=0.9\linewidth]{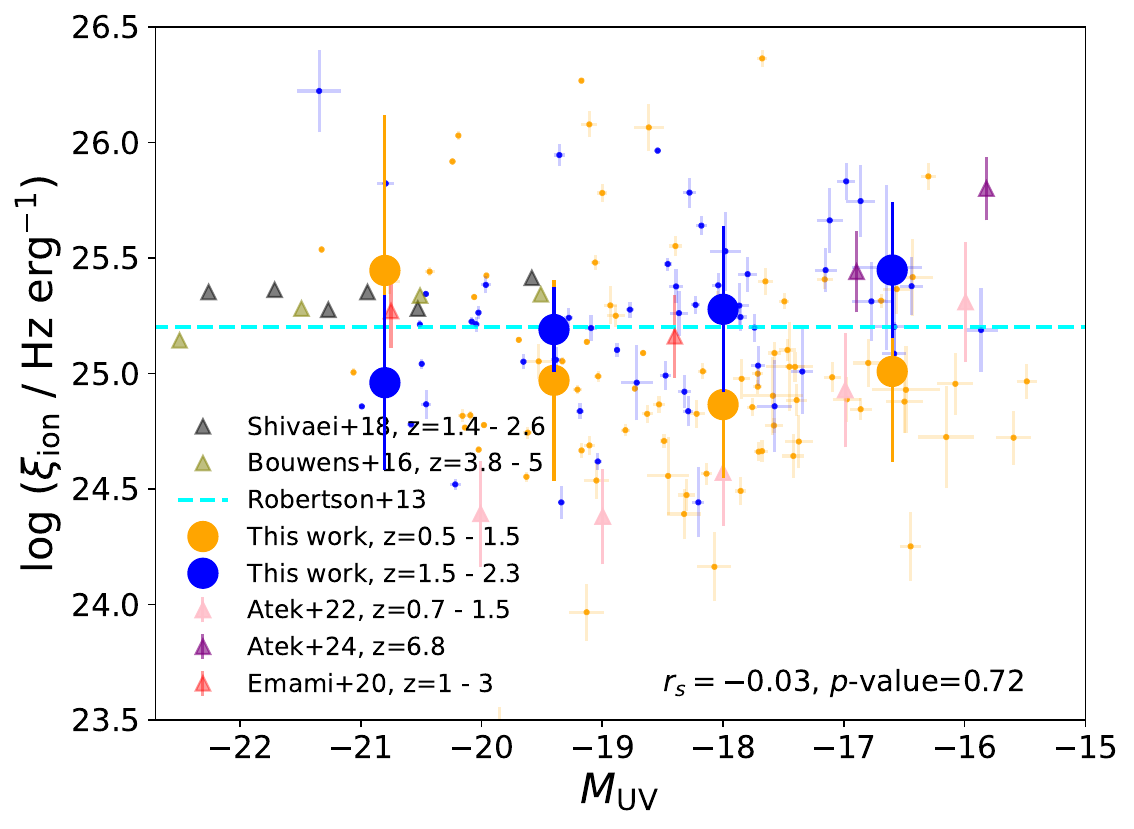}
\caption{
The dependence of \(\xi_{\rm ion}\) on \(M_{\rm UV}\). 
The format is the same as in Figure~\ref{fig5_Xi_ion_vs_UV_slope}. The large circles indicate the running median \XiIon\ in bins of \MUV\ for the low-\(z\) (orange) and high-\(z\) (blue) subsamples. 
The high-$z$ subsample exhibits a gradual increase in \XiIon\ toward fainter UV luminosities, with an increase of ($\simeq 0.4$) dex from \MUV $\approx -22$ to \MUV $\approx -16$.
The colored triangles show trends of the \(\xi_{\rm ion}\)--\MUV\ relation reported in the literature over the redshift range \(0.7 \lesssim z \lesssim 7\). \citep{Bouwens2016, Shipley2018, Emami2020, Atek2022, Atek2024} (Section \ref{subsec:3_2_1_Xi_ion_vs_M_UV}).
}
\label{fig6_Xi_ion_M_UV}
\end{figure*}
%===========================================

In this section, we investigate the trends of \XiIon\ with UV absolute magnitude ($M_{\rm UV}$). It has been extensively studied whether \XiIon\ depends on galaxy UV luminosity \citep{Bouwens2016, Matthee2017, Shivaei2018, Lam2019,  Atek2022, Simmonds2024b, Pahl2025, Llerena2025}, particularly whether UV-bright, massive galaxies or their lower-mass counterparts are more efficient producers of ionizing photons.

Figure \ref{fig6_Xi_ion_M_UV} shows the distribution of \XiIon\ as a function of $M_{\rm UV}$ for our sample galaxies, compared with values from the literature. Our analysis extends previous work to fainter galaxies, reaching $M_{\rm UV} \sim -16$. Overall, we find no clear dependence of \XiIon\ on $M_{\rm UV}$ when considering the full sample, as indicated by the distribution of individual galaxies (orange and blue points) and a negligible Spearman correlation coefficient ($r_{\rm S} = -0.03$) with a corresponding $p$-value of 0.72.

However, we find different trends of \XiIon\ with $M_{\rm UV}$ depending on redshift. The low-redshift ($0.5 < z < 1.5$) subsample does not show a clear trend, except for a marginally higher median in the brightest bin ($M_{\rm UV} < -20$), which is accompanied by a large scatter of $\sim 0.7$ dex. In contrast, the high-redshift subsample shows a gradual increase in \XiIon\ toward fainter $M_{\rm UV}$, based on the running median values (large blue points), increasing from log(\XiIon ) $\approx 24.9$ to $\approx 25.4$ as $M_{\rm UV}$ varies from $-21$ to $-16$. This trend may indicate more efficient ionizing photon production in low-mass, dwarf galaxies compared to their massive counterparts at higher redshift.

The running medians of both the low- and high-redshift subsamples are broadly consistent with most previous studies at similar redshifts within $1\sigma$ uncertainties \citep[e.g.,][]{Shivaei2018, Emami2020}. However, some works \citep[e.g.,][]{Matthee2017, Atek2022} show larger deviations, particularly in the bright $M_{\rm UV} \lesssim -19$ regime, relative to both our sample and other literature results.

A comparison with higher-redshift ($3 < z < 7$) galaxies shows that they typically exhibit higher \XiIon\ values—by about $0.2-0.5$ dex in log(\XiIon )—compared to the median values of our high-redshift subsample in the $M_{\rm UV} \lesssim -18$ regime \citep{Endsley2023, Atek2024, Simmonds2024b, Pahl2025, Llerena2025}. This is qualitatively consistent with the redshift evolution of \XiIon\ observed both within our sample (Figure \ref{fig4_Xi_ion_vs_redshift}) and at higher redshifts. We further discuss the redshift evolution of \XiIon\ in Section \ref{sec:discussion}.

%-=-=-=-=-=-=Sub-Section 3.2.3 Xi_ion vs. M_star
\subsubsection{\XiIon\ vs. $M_{\rm *}$} \label{subsec:3_2_1_Xi_ion_vs_M_star}
%=====================Figure 7 Xi_ion_vs_M_star======================
%% The "ht!" tells LaTeX to put the figure "here" first, at the "top" next
%% and to override the normal way of calculating a float position.
%% The asterisk after "figure" tells the compiler to span multiple columns
%% if a two column style is selected.
\begin{figure*}[t!]
\includegraphics[width=0.9\linewidth]{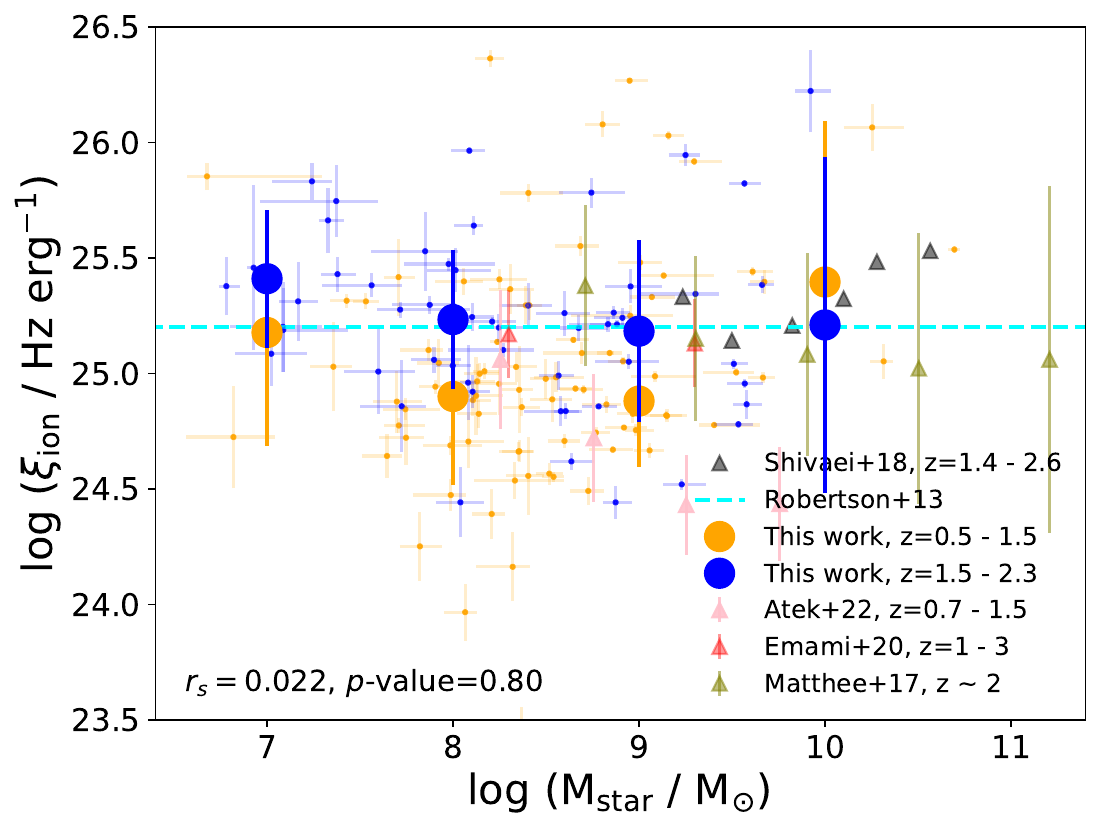}
\caption{The dependence of \(\xi_{\rm ion}\) on \Mstar. The format is the same as in Figure~\ref{fig6_Xi_ion_M_UV}. Similar to the trend observed in the \XiIon vs. \MUV , the running medians of the high-redshift subsample (large blue circles) exhibit a gradual increase in \XiIon\ toward lower stellar masses, spanning the range \(7 \lesssim \log(M_{\star}/M_{\odot}) \lesssim 10\) (Section \ref{subsec:3_2_1_Xi_ion_vs_M_star}).
}
\label{fig7_Xi_ion_vs_M_star}
\end{figure*}
%===========================================

Similar to the trends of \XiIon\ with \MUV, the dependence of \XiIon\ on stellar mass (\Mstar ) has been investigated over a broad redshift range ($0.7 \lesssim z \lesssim 10)$ \citep[e.g.,][]{Matthee2017, Shivaei2018, Emami2020,  Pahl2025, Llerena2025}. 
We obtain the \Mstar\ values of our sample galaxies from the multi-band  UNCOVER+MeGaScience catalog \citep{Wang2024}, in which the authors derived stellar masses through non-parametric SED fitting using the Prospector software. 
A comparison between our adopted grism redshift and the photometric redshift from the UNCOVER+MeGaScience SED fits shows good agreement, as shown in the Appendix. This confirms that the derived stellar mass is based on a photometric redshift that is consistent with the grism redshift.
Figure \ref{fig7_Xi_ion_vs_M_star} shows the relationship between \XiIon\ and \Mstar\ for our sample galaxies, compared with results from other studies at similar redshifts \citep{Matthee2017, Shivaei2018, Emami2020,  Atek2022}.
The overall distribution and the corresponding running median \XiIon\ values in different stellar mass bins are consistent, within the $1\sigma$ population scatter, with those reported in previous studies at similar redshifts. In addition, our analysis extends these investigations to lower-mass galaxies, reaching down to intrinsic log (\Mstar /$M_{\odot}$) $\simeq 7$, by leveraging the strong gravitational lensing effect.

As with \MUV , we find a gradual increase in \XiIon\ with \textit{decreasing} stellar mass in our high-redshift subsample. Specifically, the running median values show an increase of $\sim 0.2$ dex in log \XiIon\ from log (\Mstar /$M_{\odot}) \simeq 10$ to log (\Mstar /$M_{\odot}) \simeq 7$, suggesting enhanced ionizing photon production efficiency in low-mass galaxies at high redshift ($1.5 < z < 2.4$).
In contrast, the low-redshift subsample does not exhibit a trend, although we do observe a $\sim 0.3$ dex increase in the median log \XiIon\ in the lowest-mass bin relative to the next more massive bin.

Thus, the overall trends of \XiIon\ with \Mstar\ are qualitatively consistent with those observed with \MUV . Any quantitative differences are likely attributable to variations in the stellar mass-to-UV light ratios of galaxies.

%=====================Figure 8 L(Ha) vs. M_Star and Xi_ion and delta(H-a) ======================
%% The "ht!" tells LaTeX to put the figure "here" first, at the "top" next
%% and to override the normal way of calculating a float position.
%% The asterisk after "figure" tells the compiler to span multiple columns
%% if a two column style is selected.
\begin{figure*}[t!]
\includegraphics[width=1\linewidth]{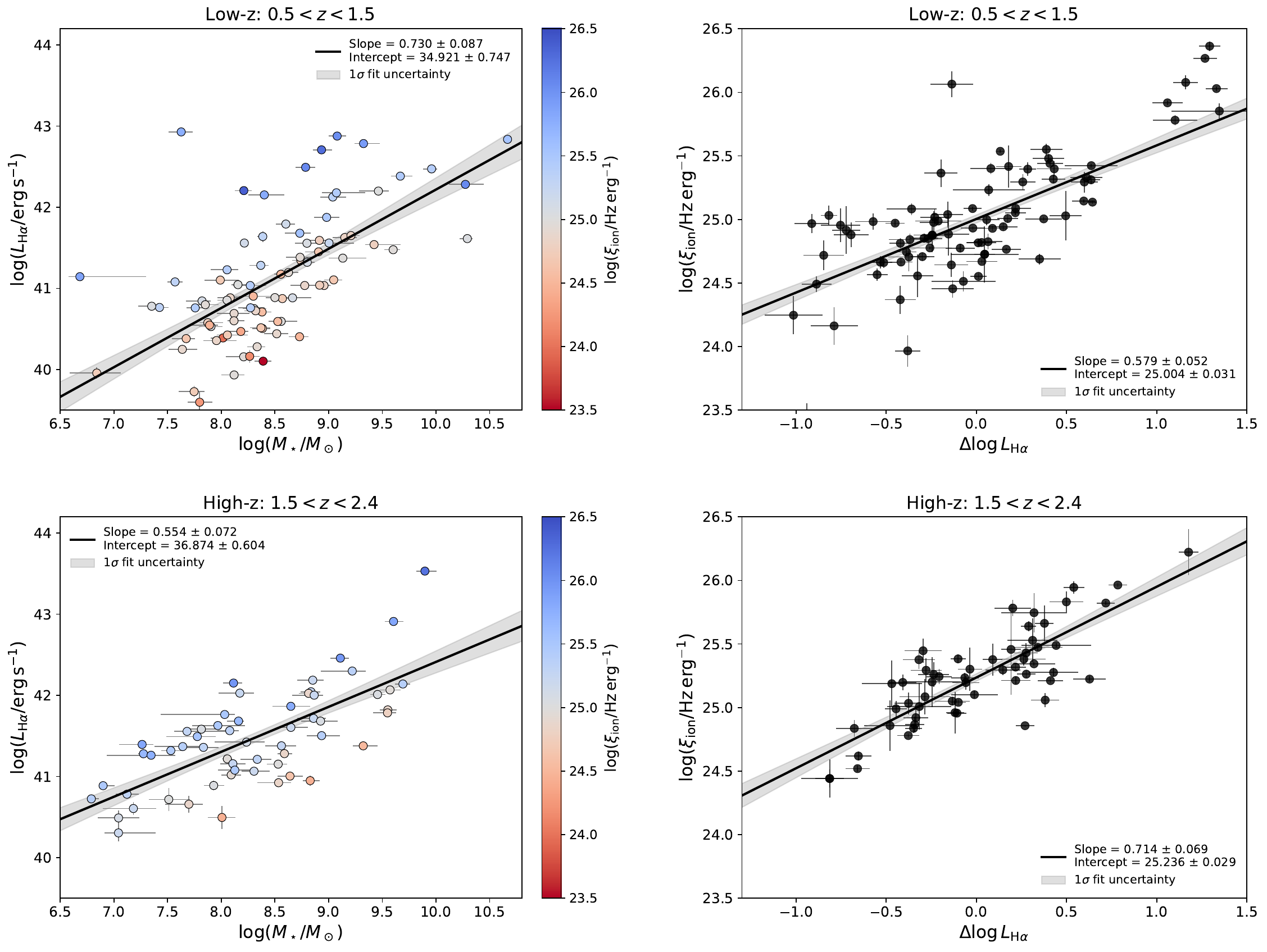}
\caption{Left panels: The \Ha\ luminosity vs. stellar mass relation (analogous to the SFR–\Mstar\ relation with an appropriate \Ha-to-SFR conversion) for the low-$z$ (top) and high-$z$ (bottom) subsamples. The points are color-coded by \XiIon . The black solid line indicates the best-fit relation, with the gray shaded region indicating the associated 1$\sigma$ uncertainty. The fitted slope and intercept are shown in each panel. Galaxies above the star-forming main sequence (SFMS) tend to have higher \XiIon\ than those below it.
Right panels: The distance in $\log(L_{\rm H\alpha})$ from the best-fit SFMS in the corresponding left panels, $\Delta\log(L_{\rm H\alpha})$, vs. \XiIon . The format is the same as in the left panels. 
There is a clear positive correlation between $\Delta\log(L_{\rm H\alpha})$ and \XiIon\, with galaxies above the SFMS tending to have higher \XiIon\ and those below tending to have lower \XiIon . This suggests a connection between burst star formation and ionizing production efficiency, with \XiIon\ potentially increasing during burst phases and decreasing during less active (lull) phases (Section \ref{sec:discussion}).
}
\label{fig8_Xi_ion_vs_H_a_bursty_parameter}
\end{figure*}
%===========================================

%================Section 4. Discussion=============
\section{Discussion} \label{sec:discussion}
\subsection{Bursty Star Formation as a Key Driver of \XiIon}
In this study, we find several significant correlations and trends in \XiIon\ with both redshift and galaxy properties, including \BetaUV , \MUV , and \Mstar .
One of the primary factors of these trends appears to be the burstiness of star formation in galaxies—that is, the degree to which star formation occurs stochastically and sporadically rather than at a steady rate over time. By definition, \XiIon\ is the ratio of the ionizing photon production rate (primarily dominated by massive OB stars) to the non-ionizing UV luminosity, which originates not only from massive OB stars but also from longer-lived, later-type B and A stars. As a result, \XiIon\ is particularly sensitive to recent starbursts when short-lived massive OB stars are present \citep{Leitherer1995}. 
This means that recent bursts of star formation can temporarily and significantly elevate \XiIon ; once these young massive stars die off, \XiIon\ declines rapidly \citep{Emami2019, Faisst2019}.

Indeed, the dependence of \XiIon\ on recent starbursts is evident in the $L_{\rm H\alpha}$ vs. \Mstar\ relation (analogous to the SFR vs. \Mstar\ relation) of our sample galaxies. Galaxies above the star-forming main sequence (SFMS) tend to have higher \XiIon, whereas those below the sequence tend to have lower \XiIon. This trend is illustrated in the left panels of Figure \ref{fig8_Xi_ion_vs_H_a_bursty_parameter}, where the color-coded \XiIon\ values of individual galaxies vary systematically with their positions relative to the SFMS. 
In the right panels, we further quantify this trend by measuring the deviation in $\log(L_{\rm H\alpha})$, $\Delta\log(L_{\rm H\alpha})$, from the best-fit SFMS (via $\log(L_{\rm H\alpha})$ vs. $\log(M_{\rm *}/M_{\odot})$) relation. 
We find a tight, positive relation between $\Delta\log(L_{\rm H\alpha})$ and \XiIon . These results provide direct observational evidence for a connection between \XiIon\ and recent starbursts, suggesting that the \XiIon\ in individual galaxies can be elevated by burst star formation.
However, it should be also noted that this does not necessarily imply a corresponding increase in the population-averaged \XiIon. That is, if the total SFR summed over all galaxies remains approximately constant over timescales of 10--100 Myr, the population-averaged \XiIon\ may remain relatively unchanged despite the variations observed among individual galaxies.

In particular, the higher gas fractions and shorter gravitational free-fall times in high-$z$ galaxies, as proposed by simple analytic models \citep{Faucher2018} and supported by simulations \citep[e.g.,][]{Hopkins2014, Sun2023, McClymont2025}, may favor higher star formation efficiency and burstier star formation, thereby partly explaining the typically higher \XiIon\ values in our high-$z$ subsamples compared to their low-$z$ counterparts (Figure \ref{fig4_Xi_ion_vs_redshift}).

The negative trends of \XiIon\ with \BetaUV\ in Figure \ref{fig5_Xi_ion_vs_UV_slope} may be partly explained by recent bursts (i.e., young starburst ages), as illustrated by starburst population models \citep[e.g.,][]{Leitherer1995, Schaerer2002, Bruzual2003}. We also find a slightly higher median \XiIon\ in our very blue (\BetaUV\ $\lesssim -2$) subsample than in the less blue (\BetaUV\ $>-2$) counterpart (i.e., $\log(\xi_{\rm ion}/[\rm{Hz\ erg^{-1}}]) = 25.14 \pm 0.40$ vs. $24.93 \pm 0.64$ for the low-$z$ subsample and $25.31 \pm 0.77$ vs. $25.21 \pm 0.49$ for the high-$z$ subsample). However, it should also be noted that the model tracks span only a narrow range of \BetaUV\ ($-2.7$ to $-2$) compared to the wider distribution observed in galaxies. This suggests that other factors, such as dust, may play a more significant role in driving the observed anti-correlation between \XiIon\ and \BetaUV . Our findings are qualitatively consistent with previous studies \citep[e.g.,][]{Bouwens2016}.

In addition to \BetaUV , our analysis shows that \XiIon\ also depends on galaxy \MUV\ and \Mstar , increasing toward fainter \MUV\ and lower stellar masses (Figures \ref{fig6_Xi_ion_M_UV} and \ref{fig7_Xi_ion_vs_M_star}, respectively). These trends are particularly pronounced in our high-$z$ subsample ($1.5 < z < 2.4$) compared to the low-$z$ subsample. Specifically, we find that log(\XiIon ) is higher by $0.2-0.4$ dex in the high-$z$ subsample at fixed \MUV\ and \Mstar , except in the brightest and most massive bins.

While further investigation is needed to understand why low-mass galaxies (i.e., log(\Mstar/ $M_{\odot}$) $\lesssim 8$ in our sample) exhibit higher \XiIon\ values, this trend may be related to their physical properties, which could favor frequent bursts and lower metallicities that produce hotter stars. Compared to more massive galaxies, low-mass galaxies may be more susceptible to disk instabilities and fragmentation, have higher gas fractions, and exhibit smaller sizes and thus shorter dynamical timescales. These properties may promote frequent bursts and enhance \XiIon\ during these episodes. Frequent bursts in low-mass galaxies (log(\Mstar/ $M_{\odot}$) $\lesssim 9$) have been suggested by observations \citep[e.g.,][]{Weisz2012, Emami2019, Faisst2019, Atek2022, Perry2025} and supported by analytic models and simulations \citep[e.g.,][]{Hopkins2014, Faucher2018, Sun2023, McClymont2025}.

Although burstiness appears to be the primary factor driving the observed trends of \XiIon\  with redshift and galaxy properties (\BetaUV , \MUV , and \Mstar ) in our study, other factors may also contribute. For example, previous studies have reported a moderate anticorrelation between \XiIon\ and gas-phase metallicity for galaxies at $1 < z < 7$ \citep{Pahl2025, Llerena2025}, suggesting that lower metallicity is associated with higher \XiIon .
This trend may partly arise because low-metallicity stars have hotter surface temperatures and therefore produce more ionizing radiation than their higher-metallicity counterparts \citep[e.g.,][] {Leitherer1995, Stanway2016, Chisholm2019}.

In addition, high ionization states—often inferred from elevated \OIII /\OII\ line ratios—and/or large equivalent widths of emission lines such as \OIII\ and \Ha\ are known to correlate positively with \XiIon\ \citep{Chevallard2018, Reddy2018, Tang2019}. 
These correlations have been observed across both low-redshift ($0 < z < 2$) and high-redshift galaxies ($1 < z < 7$), particularly in recent studies based on JWST data \citep{Pahl2025, Simmonds2024a, Llerena2025}. 
Other galaxy properties, such as specific star formation rate (sSFR) \citep{Castellano2023, Llerena2025} and compact star formation, often characterized by star formation surface density ($\Sigma$SFR) \citep{Castellano2023}, are also known to show positive correlations with \XiIon .

An interesting direction for future work would be to investigate whether these correlations between \XiIon\ and the galaxy properties discussed above remain valid in low-mass galaxies (log (\Mstar /$M{\odot}$) $\lesssim 8.5$), or whether the relations exhibit different behavior, such as a flattening at the low-mass end.

%================Section 5. Summary=============
\section{Summary and Conclusions} \label{sec:summary}

In this study, we investigate the ionizing photon production efficiency (\XiIon ) of galaxies and its dependence on redshift and other galaxy properties over the range $0.5 < z < 2.4$. We directly constrain \XiIon\ for our uniformly selected sample of galaxies and extend previous analyses to include low-mass systems down to log(\Mstar /$M_{\odot} \approx 7$) and \MUV\ $\approx -16.5$. 
This is made possible by uniquely leveraging gravitational lensing magnification in combination with deep JWST/NIRISS grism spectroscopy, which provides \Ha\ flux, and deep HST imaging, which constrains the rest-frame UV continuum luminosity, targeting the Abell 2744 cluster.

The key findings of this work are as follows:
\begin{itemize}

\item The \XiIon\ distribution of our sample galaxies has median values of log \XiIon\ $=24.95 \pm 0.42$ and log \XiIon\ $=25.23 \pm 0.38$ for the low-redshift ($0.5 < z < 1.5$) and high-redshift ($1.5 < z < 2.4$) subsamples, respectively. 
These representative values, as well as the overall \XiIon\ distribution of our sample galaxies, are consistent within uncertainties with results from previous studies at similar redshifts (Figure \ref{fig3_Xi_ion_distribution}).

\item We find clear redshift evolution in \XiIon\ over the range $0.5 < z < 2.4$, such that galaxies during Cosmic Noon exhibit, on average, $\approx 0.4$ dex higher log(\XiIon ) than their lower-redshift counterparts at $z \sim 0.6$, indicating more efficient production of ionizing radiation in high-redshift galaxies (Figure \ref{fig4_Xi_ion_vs_redshift}). 

\item We find a significant anti-correlation ($\approx 3\sigma$) between \XiIon\ and the UV continuum slope (\BetaUV ), such that galaxies with steeper (i.e., bluer) \BetaUV\ tend to exhibit higher \XiIon\ values, independent of redshift. 
A comparison with starburst model tracks suggests that young starbursts may play an important role in driving both blue \BetaUV\ and high \XiIon\ in blue galaxies (\BetaUV\ $\lesssim -2$), whereas dust may play a more significant role in less blue galaxies (Figure \ref{fig5_Xi_ion_vs_UV_slope}).

\item We find a moderate dependence of \XiIon\ on galaxy UV luminosity (\MUV ) and stellar mass (\Mstar ), particularly within our high$-z$ subsample, such that galaxies with fainter \MUV\ and lower \Mstar\ tend to exhibit higher median \XiIon\ values. 
Specifically, high$-z$ galaxies with faint \MUV\ $\sim -16.5$) show median \XiIon\ values that are $\approx 0.4$ dex higher than those of brighter galaxies with \MUV\ $\sim -21$ (log (\XiIon ) 25.4 vs. 25; Figure \ref{fig6_Xi_ion_M_UV}). 
Similarly, dwarf galaxies in our high$-z$ subsample (log \Mstar\ $\approx 7$) exhibit log (\XiIon ) values $\approx 0.2$ dex higher than those of more massive galaxies with log \Mstar\ $\approx 9.5$ (Figure \ref{fig7_Xi_ion_vs_M_star}). These results suggest that high-redshift dwarf galaxies are particularly efficient producers of ionizing radiation.

\item We find a clear positive correlation between \XiIon\ and the distance from the SFMS, with galaxies above the main sequence tending to have higher \XiIon\ and those below tending to have lower \XiIon\ (Figure \ref{fig8_Xi_ion_vs_H_a_bursty_parameter}). This suggests a connection between burst star formation and ionizing photon production efficiency, with \XiIon\ potentially increasing during burst phases and decreasing during less active (lull) phases (Section \ref{sec:discussion}).

\end{itemize}

In conclusion, our results suggest that low-mass, blue-UV galaxies at high redshifts are efficient producers of ionizing radiation, and that burst star formation is among the primary factors driving elevated \XiIon\ values.
This interpretation is consistent with previous observational studies \citep[e.g.,][]{Atek2022} and is further supported by semi-analytic models and simulations indicating that high-redshift and low-mass galaxies experience bursts of star formation activities, likely due to their denser gas reservoirs and shorter dynamical timescales \citep{McClymont2025}.
Although the escape fraction of ionizing photons in dwarf galaxies remains poorly constrained, the high number densities of dwarf galaxies together with their elevated \XiIon , as supported by our results spanning from low redshift to Cosmic Noon, strengthen the idea that dwarf galaxies are likely major contributors to cosmic reionization. Future studies focusing on the escape fraction of dwarf galaxies and more detailed reionization models will provide further insight into the role of dwarf galaxies in driving the reionization process.

%=====================Appendix figure Figure phot_z vs. grism_z comparison ======================
%% The "ht!" tells LaTeX to put the figure "here" first, at the "top" next
%% and to override the normal way of calculating a float position.
%% The asterisk after "figure" tells the compiler to span multiple columns
%% if a two column style is selected.
\begin{figure}[h]
\includegraphics[width=1\linewidth]{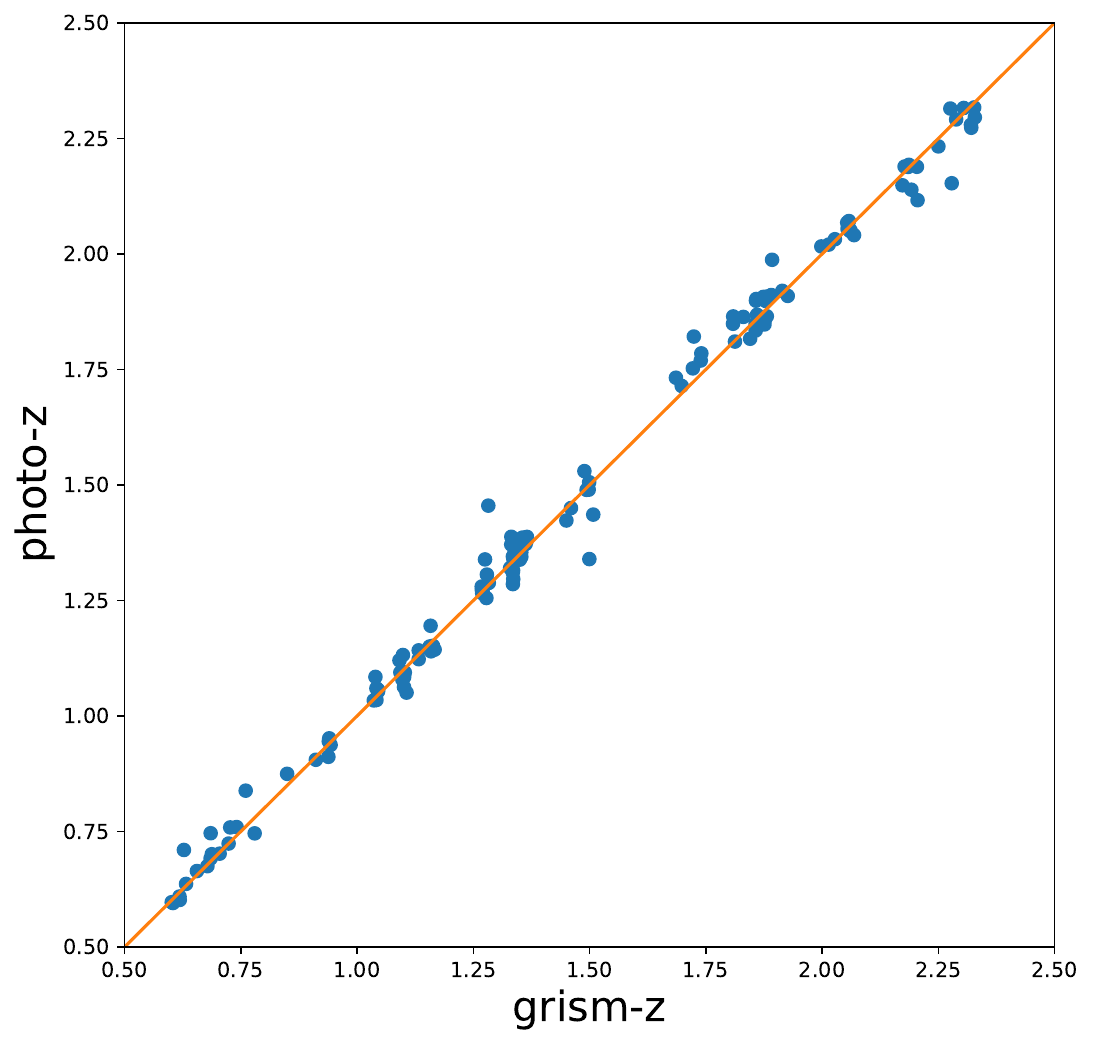}
\caption{Comparison of photometric redshifts from the UNCOVER+Mega Science catalogs \citep{Wang2024} and grism redshifts \citep{Watson2025} for our sample galaxies.
The two redshift estimates are in good agreement.
}
\label{fig9_Appendix_phot_z_vs_grism_z}
\end{figure}
%===========================================

%%%%%%%%%%%%%%%%%%%%%%%%%%%%%%%%%%%%%%%%%%%%%%%%%%%%%%%%%%%%%%
\begin{acknowledgements}
K.J.K. thanks Matthew A. Malkan and Haojing Yan for helpful discussions.
\end{acknowledgements}

% Please note that we have included the references below in
% order to compile the document, but we ask you to:
\bibliographystyle{aa} % style aa.bst
\bibliography{references_full} % your references Yourfile.bib

%%%%%%%%%%%%%%%%%%%%%%%%%%%%%%%%%%%%%%%%%%%%%%%%%%%%%%%%%%%%%%%
% Appendices must be placed after   \end{thebibliography}
% They will be placed automatically on a new page.
%%%%%%%%%%%%%%%%%%%%%%%%%%%%%%%%%%%%%%%%%%%%%%%%%%%%%%%%%%%%%%%
\begin{appendix}

\section{Comparison of Grism redshift with Photometric redshift}
Figure \ref{fig9_Appendix_phot_z_vs_grism_z} shows a comparison between our adopted grism redshifts and the photometric redshifts from the UNCOVER+MeGaScience SED fits, from which we adopt the stellar masses of our sample galaxies. The two redshift estimates show good agreement.

\end{appendix}
\end{document}